\documentclass[journal,twoside,web]{ieeecolor}
\usepackage{generic}
\usepackage{cite}
\usepackage{amsmath,amssymb,amsfonts}
\usepackage{graphicx}
\usepackage{textcomp}

\usepackage[hidelinks]{hyperref}
\usepackage{xr-hyper}

\usepackage{booktabs}
\usepackage{tabularx}
\usepackage[most]{tcolorbox}
\usepackage{listings}

\lstdefinestyle{vastyle}{
  language=Verilog,
  morekeywords={analog,electrical,ddt,idt,abs,sqrt,pow,from,inf},
  basicstyle=\ttfamily\scriptsize,
  keywordstyle=\bfseries,
  commentstyle=\itshape\color{black!60},
  numbers=left,
  numberstyle=\ttfamily\tiny\color{black!70},
  numbersep=7pt,
  stepnumber=1,
  firstnumber=1,
  tabsize=2,
  keepspaces=true,
  showstringspaces=false,
  breaklines=true,
  breakindent=2em,
  columns=fullflexible
}

\newtcblisting{valisting}[1]{
  enhanced, breakable, listing only,
  sharp corners, boxrule=0.6pt,
  colback=white, colframe=black,
  colbacktitle=black!8, coltitle=black,
  fonttitle=\bfseries\small,
  title={#1},
  left=14pt, right=4pt, top=4pt, bottom=4pt,
  listing options={style=vastyle}
}

\begin{document}

\title{A Physics-Based Compact Circuit Model for Plasticity in
Graphene--Ionic Artificial Synaptic Transistors}

\author{%
  \makebox[\textwidth][c]{\shortstack[c]{%
    Shaan Sidhwani\textsuperscript{*}, Utkarsh Misra\textsuperscript{*}, \textit{Graduate Student Member, IEEE},\\
    Philip Varkey, \textit{Graduate Student Member, IEEE},
    Deji Akinwande, \textit{Fellow, IEEE}, \\and Jean Anne C. Incorvia, \textit{Senior Member, IEEE}%
  }%
  \thanks{\textsuperscript{*}Shaan Sidhwani and Utkarsh Misra
  contributed equally to this work.}%
  \thanks{This research was supported by the U.S. National Science Foundation (NSF) under CCF Award 2246855. Deji Akinwande acknowledges support from the Cockrell Family Regents Chair Endowment.}%
  \thanks{Shaan Sidhwani was with the Department of Physics,
  The University of Texas at Austin, Austin, TX 78712 USA.
  He is now with the Department of Materials Science and Engineering,
  Cornell University, Ithaca, NY 14853 USA.}%
  \thanks{Utkarsh Misra, Philip Varkey, Deji Akinwande, and
  Jean Anne C. Incorvia are with the Chandra Family Department of Electrical and Computer Engineering and the Microelectronics Research
  Center, The University of Texas at Austin, Austin, TX 78712 USA.
  (Corresponding author: Jean Anne C. Incorvia, e-mail:
  incorvia@austin.utexas.edu.)}%
}
}

\maketitle

\begin{abstract}

Ionically gated graphene electrochemical random-access memory (ECRAM) devices are in development as synaptic elements for neuromorphic computing and biosensing, but their integration into larger circuits requires compact models that capture their transient, history-dependent conductance. Existing graphene field-effect transistor and ECRAM models are quasi-static and do not address pulse-driven potentiation, depression, and retention. In this work, we develop an equivalent electrical model for graphene–ionic ECRAM synaptic elements and validate it against experimentally measured device behavior. A physics-based compact circuit model is implemented in Keysight Advanced Design System, and model parameters are fit to devices fabricated using two ionic polymer membranes of different thickness to validate the model's ability to reproduce thickness-dependent changes in conductance modulation and temporal response. Rather than explicitly modeling ion transport at the microscopic or atomistic level, the model provides an electrical equivalent of the experimentally observed device dynamics. These results establish a practical framework for incorporating graphene–ionic synaptic devices into circuit simulations and evaluating their integration into larger computing and sensing architectures. In addition to enabling system level analysis of the synaptic elements, the model also provides design guidance by predicting how changes in device geometry affect conductance modulation during programming.
\end{abstract}


\section{Introduction}

\IEEEPARstart{A}{dvances} in hardware-based edge neural network accelerators have driven growing interest in artificial synaptic devices that utilize ionic transport to realize analog conductance modulation \cite{kim2019, gross2026, aluru2026, faruque2025}. Ionic devices, or electrochemical random-access
memory (ECRAM) offer a dual role as sensing and computing primitives across the CMOS+X and Bio+X regimes. Their reliance on ion transport makes them particularly well suited for interfacing with biological systems, where ions likewise mediate signaling and information processing \cite{vandeBurgt2017, keene2020}. These applications span bio-interfacing ionic synapses, sensors with in-memory computing capabilities, and nanoscale devices integrated with CMOS technologies, making device dimensions from millimeters to nanometers and operating times from milliseconds to nanoseconds relevant across this diverse landscape \cite{kim2019, gross2026, faruque2025, vandeBurgt2017, keene2020, onen2022, zhao2024, misra2026, miao2023, he2024long, he2024lateral, kireev2022, liu2024}. In the CMOS+X regime, ionic devices offer potential advantages in radiation tolerance and precise and ultra-low energy conductance control, enabling finely tunable states for computation \cite{gross2026}. Although operating speed has traditionally been a limitation, recent studies have demonstrated nanosecond-scale switching in ionic devices, suggesting their potential to compete with other emerging technologies \cite{onen2022}. A wide range of such devices have been experimentally demonstrated, with most studies emphasizing individual device characteristics or small-array operation \cite{talin2025, cui2024}. Among these, graphene–ion interfaces have emerged as a comprehensive platform for ionic sensing and neuromorphic computing \cite{zhao2024, misra2026}. Previous studies have demonstrated graphene as a sensitive channel material for detecting ionic redistribution within an adjacent medium \cite{miao2023, he2024long, he2024lateral, mackin2014}. In particular, graphene gated by Nafion, a proton-conducting polymer electrolyte, has been established as a versatile platform for biocompatible neuromorphic devices \cite{kireev2022, liu2024}. Generally, graphene–solid electrolyte interfaces exhibit conductance modulation (pulse-dependent potentiation and relaxation) that is enabled by both the time-dependent ionic response near the polymer–graphene interface and graphene quantum capacitance, which arises from graphene's finite density of states \cite{john2004, xia2009}.

Though ionically gated and quantum capacitance-limited graphene ECRAM devices have advanced, their translation to larger circuits necessitates a compact electrical representation that can be incorporated into standard circuit simulation environments \cite{aluru2026}. Graphene field-effect transistor (gFET) compact modeling has advanced from an exactly solvable model of metal-oxide gating in the quantum capacitance limit \cite{parrish2012} to electrolyte-gated models that fit experimental I–V data to within ~2\% \cite{mackin2014}. However, these models are quasi-static, leaving the transient and retention behavior of graphene--ionic devices scarcely addressed.

Here, we present a physics-based Verilog-A equivalent circuit model, simulated in Keysight Advanced Design System (ADS), in which a single interfacial charge state governs the in-series graphene quantum capacitance and electric double-layer (EDL) capacitance combination. Macroscale graphene--Nafion synaptic transistors are fabricated with Nafion-115 ($\sim$130~$\mu$m) and Nafion-117 ($\sim$180~$\mu$m) membranes to validate the model. The 130~$\mu$m devices exhibit an average per-pulse conductance change of $0.082 \pm 0.026$~mS/pulse, approximately twice that of the 180~$\mu$m devices ($0.040 \pm 0.017$~mS/pulse), alongside a larger average conductance range ($1.99 \pm 1.41$ versus $0.970 \pm 0.887$~mS). Fits to representative devices reproduce the ramping-test response, yielding normalized-range root-mean-squared errors (NRMSE) of 17.64\% (130~$\mu$m) and 10.18\% (180~$\mu$m), with the ionic relaxation time held constant at 100~s. These results establish a circuit-level framework for interpreting synaptic behavior in graphene–Nafion devices.

\section{Methods}

\begin{figure}[!t]
    \centering
    \includegraphics[width=\linewidth]{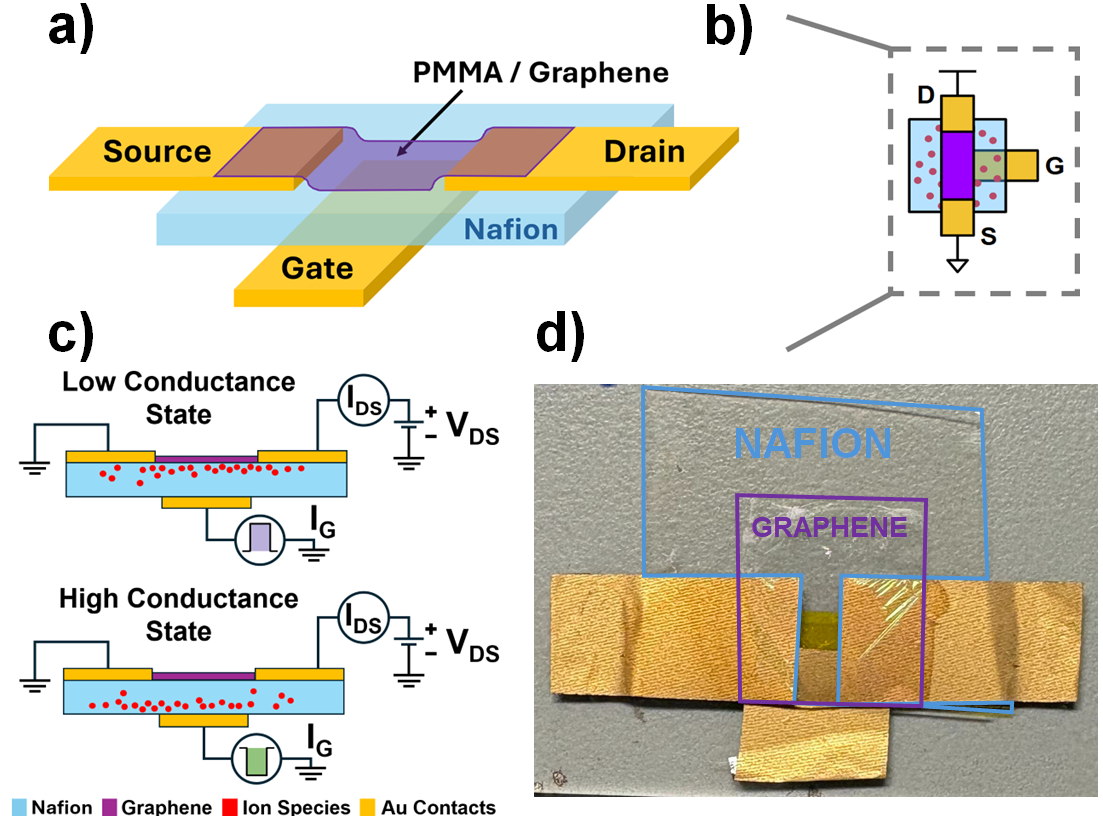}
    \caption{Graphene-Nafion synaptic transistor device design and test schematic. \textbf{a)} Lateral view of the device structure, showing source (S), drain (D), and gate (G) terminals. \textbf{b)} Top view of the schematic. \textbf{c)} Device test schematic with read and write operations. The dynamics are controlled by the write pulse, $I_{\mathrm{G}}$, while the dynamics are read by voltage applied across the graphene channel from drain and source terminals, $V_{\mathrm{DS}}$. \textbf{d)} Photograph of a macroscale graphene-Nafion synaptic transistor on glass substrate. The graphene channel length is 2 mm.}
    \label{fig:ExpSchem}
\end{figure}

The graphene synaptic devices were configured as three-terminal electrolyte-gated gFETs, illustrated in Fig.~\ref{fig:ExpSchem}a,b. Each device consisted of a trilayer graphene channel positioned on the top surface of a Nafion ionic gating membrane, with gold source and drain electrodes contacting the graphene channel and a gold gate electrode orthogonally located on the opposite side of the membrane. A schematic of the device response to input write pulses is shown in Fig.~\ref{fig:ExpSchem}c, and an optical image of a representative device is presented in Fig.~\ref{fig:ExpSchem}d.

For fabrication, the gold gate electrode was first attached to the underside of the Nafion membrane using Kapton tape, and the gate–Nafion assembly was mounted flat on a glass slide. Gold tape source and drain electrodes were then placed on the top surface of the Nafion membrane with a separation defining the channel length \cite{kireev2022, varkey2026}. The trilayer graphene was subsequently transferred using tattoo paper method to form the channel across the source and drain electrodes \cite{kireev2021}.

The trilayer channel graphene was prepared using chemical vapor deposition (CVD) on copper foil (Grolltex) and a polymethylmethacrylate (PMMA)-assisted wet-transfer process. After PMMA spin coating (2500 rpm, 60 s) and hard baking (200$^\circ$C, 15-20 min), the copper foil was etched overnight in 0.1 M ammonium persulfate. The resulting free-floating PMMA/graphene film was rinsed in deionized water, transferred onto tattoo paper, placed face-up on distilled water for 15 minutes to release the film from its tattoo paper backing, and subsequently conformally transferred onto the target substrate to form the channel for the pre-patterned drain and source contacts. Devices were assembled on glass substrates using either Nafion-115 ($\sim$130 $\mu$m average dry thickness) or Nafion-117 ($\sim$180 $\mu$m). Following graphene transfer, the devices were dried for at least 30 minutes to establish a reproducible baseline hydration state prior to electrical characterization.

\subsection{Electrical Characterization}
\label{subsec:characterization}

Electrical characterization was performed using a three-probe electrical probe station, with separate probes contacting the gate, source, and drain electrodes. A Keysight B2902A Precision Source/Measure Unit was used to apply the gate stimuli and drain--source bias and to record the corresponding electrical response. Device conductance was monitored through the drain--source current, $I_{\mathrm{DS}}$, under a constant drain--source bias, $V_{\mathrm{DS}}$, while the applied gate stimulus modulated the device state through ionic gating. The corresponding gate current, $I_{\mathrm{G}}$, was recorded during programming. Instrument control and data acquisition were performed using Keysight B2900 Quick IV Measurement Software.

Current-voltage transfer characteristics were measured by sweeping the gate voltage, $V_{\mathrm{GS}}$, from $-0.5$~V to $+3$~V and back to $-0.5$~V for two full cycles, with $V_{\mathrm{DS}}$ held constant at 100 mV, to extract $I_{\mathrm{DS}}$. Ramping characterization probed the accessible range of analog conductance states by applying trains of 20 negative gate current pulses (potentiation) followed by 20 positive gate current pulses (depression), with $I_{\mathrm{DS}}$ measured continuously as each pulse modulates the channel conductance. The levels test applied gate current pulses of two distinct magnitudes, applying potentiation and depression pulses of each amplitude in 5-second intervals to assess the stability of five distinct conductance states and the stability of each state over the interval between pulses. The LTP/STP test applied 50 negative gate current pulses in rapid succession to maximally potentiate the device, after which gate stimulation ceased and the channel conductance was monitored for the following 450 seconds. This protocol isolates two decay regimes: a fast initial decay corresponding to short-term potentiation (STP) and a persistent residual offset corresponding to long-term potentiation (LTP). Additional electrical characterization is reported in Supplementary Materials Section~S1.

\subsection{Physics-Based Compact Circuit Simulation}

\begin{figure}[h]
    \centering
    \includegraphics[width=\linewidth]{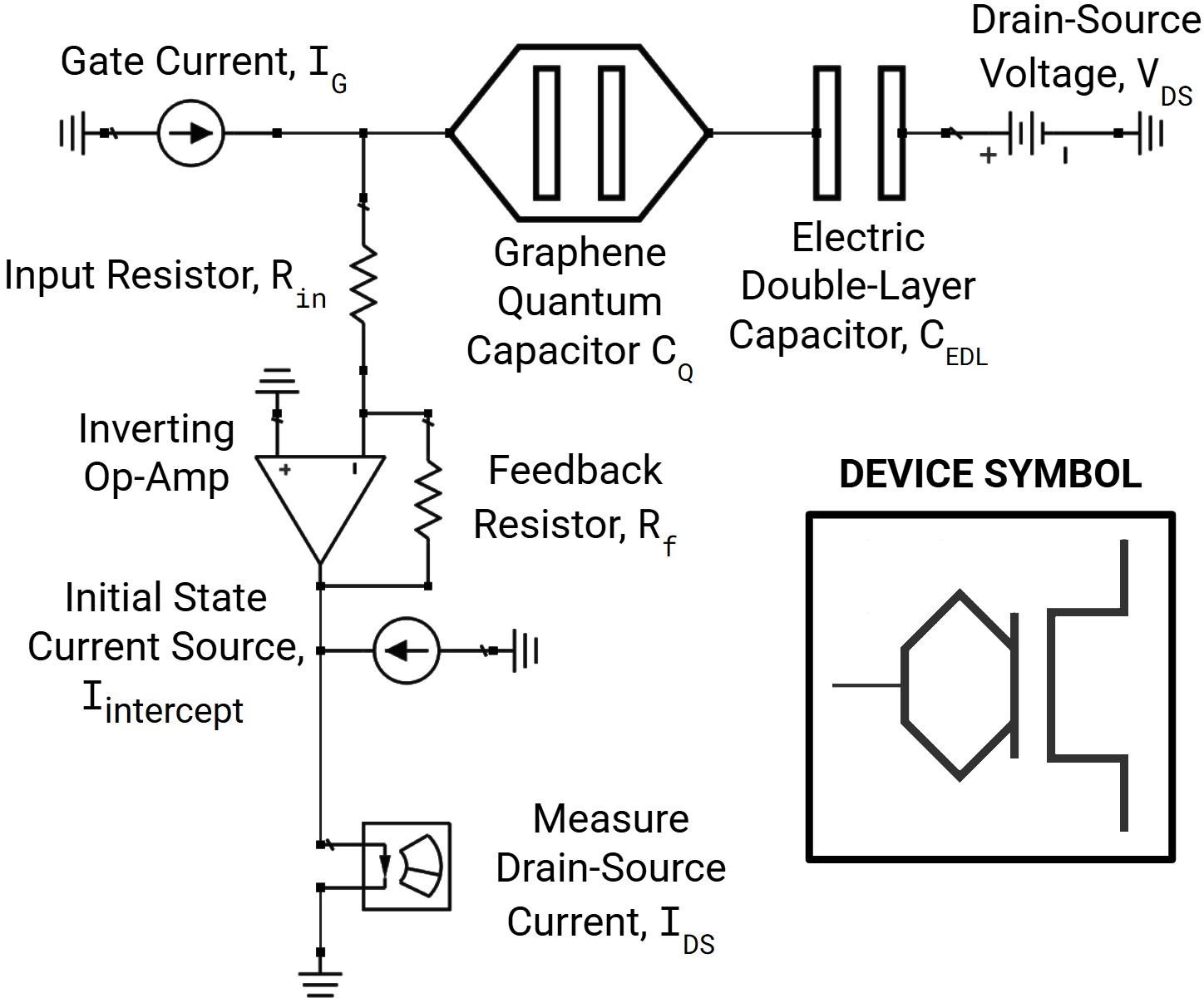}
    \caption{Compact graphene--ionic synaptic transistor equivalent circuit model in Keysight ADS. The graphene quantum capacitor, $C_Q$, and electric double-layer capacitor, $C_{\mathrm{EDL}}$, are parametric in-series capacitors implemented in Verilog-A. The channel drain--source voltage, $V_{\mathrm{DS}}$, biases the channel; $I_{\mathrm{G}}$ inputs programming gate pulses; and the measured drain--source current, $I_{\mathrm{DS}}$, is proportional to the instantaneous voltage across both capacitors, reproducing the conductance modulation observed experimentally. $-R_f / R_{\mathrm{in}}$ controls the operational amplifier voltage gain, and $I_{\mathrm{intercept}}$ dictates the $t=0$ device conductance. The device symbol in Keysight ADS is presented on the bottom right.}
    \label{fig:SimSchem}
\end{figure}

A compact equivalent-circuit model, displayed in Fig.~\ref{fig:SimSchem}, was implemented in the Keysight ADS software to reproduce the experimental pulse-driven conductance dynamics of graphene--ionic devices. The model describes device dynamics through a single interfacial charge state, $Q_\mathrm{G}(t)$, that is driven by programming gate pulses, saturates at finite magnitude, and relaxes according to an ionic time constant, $\tau_{\mathrm{ion}}$. Transient simulations were performed according to the duration of the experimental ramping test. A sweep of the model parameters described in Table~\ref{tab:ADS_parameters} was used to identify their combination that minimizes the mean squared error (MSE) in a fit to the experimental $I_{\mathrm{DS}}$ ramping test traces.

The Verilog-A compact model is built around two custom dynamic capacitor elements, the graphene quantum capacitance ($C_\mathrm{Q}$) and EDL capacitance ($C_{\mathrm{EDL}}$), which accumulate and discharge according to ionic redistribution at the graphene--ionic interface (the Verilog-A description for each capacitor element is provided in Section~S3 of the Supplementary Materials). The values of both capacitors are primarily governed by the state of $Q_\mathrm{G}(t)$ along with the value of other model parameters. In the circuit topology, a current pulse source delivers time-varying programming gate pulses, $I_{\mathrm{pulse}}(t)$, to the series combination of $C_\mathrm{Q}$ and $C_{\mathrm{EDL}}$, which is terminated by a DC voltage source, $V_{\mathrm{DS}} = 100$~mV, equal to the read bias used in the experiments. Downstream of the capacitors, the pulse node also drives an inverting operational amplifier stage with input resistor $R_{\mathrm{in}}$ and feedback resistor $R_f$, giving a closed-loop voltage gain of $-R_{f}/R_{\mathrm{in}}$. The gain magnitude sets how strongly a gate pulse is transduced into a change in graphene channel conductance (similarly to controlling the Nafion mobile ion population), and the negative-gain configuration was deliberately chosen such that negative gate pulses increase the simulated drain--source conductance and positive pulses decrease it, matching the polarity of devices in experiment. A constant offset current, $I_{\mathrm{intercept}}$, is applied at the amplifier output to set the initial $t=0$ channel conductance level, and the simulated $I_{\mathrm{DS}}$, is measured with a current probe at the output node.

\begin{table}[!t]
    \centering
    \caption{Parameters for Tuning the Graphene--Ionic Synaptic Transistor Model in Keysight ADS.}
    \label{tab:ADS_parameters}
    	\begin{tabularx}{\columnwidth}{@{}lX@{}}
        \toprule
        \textbf{Symbol} & \textbf{Parameter name (units)} \\
        \midrule
        \multicolumn{2}{l}{\textbf{Primary parameter-sweep variables}} \\
        $A_{\mathrm{CH}}$ & Graphene channel area ($\mathrm{m^2}$) \\
        $Q_{\mathrm{G,max}}$ & Maximum interfacial charge magnitude (C) \\
        $\tau_{\mathrm{ion}}$ & Ionic relaxation time constant (s) \\
        $C_{\mathrm{EDL,max}}$ & Maximum electric double-layer capacitance (F) \\
        \addlinespace[8pt]
        \multicolumn{2}{l}{\textbf{Other model and circuit parameters}} \\
        $Q_{\mathrm{G,init}}$ & Initial interfacial charge (C) \\
        $C_{\mathrm{EDL},0}$ & Zero-charge EDL capacitance (F) \\
        $I_{\mathrm{intercept}}$ & Output offset current (A) \\
        $R_{\mathrm{in}}$ & Operational-amplifier input resistance ($\Omega$) \\
        $R_f$ & Operational-amplifier feedback resistance ($\Omega$) \\
        $V_{\mathrm{DS}}$ & Drain--source bias voltage (V) \\
        \bottomrule
    \end{tabularx}
\end{table}

\subsubsection{Interfacial Charge Dynamics}

Physically, the graphene channel behaves as a voltage-controlled resistor with its conductance set by the gate-induced carrier density. The EDL formed at the graphene-electrolyte interface behaves as a nonlinear capacitor, depending on the local potential and proton concentration. The graphene quantum capacitance, arising from its finite density of states, is modulated electrostatically by ionic redistribution in Nafion. Also, the bulk Nafion membrane presents a resistance to ionic current flow between the gate electrode and the graphene surface. Hence, a physics-based RC model of the graphene--Nafion synaptic transistor is used to relate the dependence of experimental device performance on Nafion thickness (and therefore the population of mobile cations) to a compact, circuit-level description suitable for simulation. 

In our model, positive gate pulses ($I_{\mathrm{pulse}}(t) > 0$) drive mobile cations toward the graphene–Nafion interface, depleting holes in the intrinsically p-doped graphene channel and reducing its conductance. Experimentally, this p-type doping is attributed to the copper etchant and graphene transfer process, consistent with the reported literature \cite{kireev2022}. Negative gate pulses produce the opposite effect of increasing channel conductance, and the effect of the input pulse sign may be reversed by flipping the polarity of the operational amplifier in the model. Between pulses, interfacial ions relax away from the graphene–Nafion interface and diffuse into the bulk Nafion membrane. These effects are captured by

\begin{equation}
\frac{dQ_\mathrm{G}}{dt} = I_{\mathrm{pulse}}(t)\left[1 - \operatorname{sgn}\!\big(I_{\mathrm{pulse}}(t)\big)\,\frac{Q_\mathrm{G}}{Q_{\mathrm{G,\max}}}\right] - \frac{Q_\mathrm{G}}{\tau_{\mathrm{ion}}},
\label{eq:QG}
\end{equation}

with the initial condition that $Q_{\mathrm{G}}(t=0) = Q_{G,\mathrm{init}}$. Here, $Q_{\mathrm{G,\max}}$ is the interfacial charge saturation magnitude, and $\tau_{\mathrm{ion}}$ is the ionic relaxation time constant. The bracketed factor vanishes as $Q_{\mathrm{G}}$ approaches $\operatorname{sgn}(I_{\mathrm{pulse}})\,Q_{\mathrm{G,\max}}$ such that sustained positive gate pulses drive $Q_{\mathrm{G}}$ toward $+Q_{G,\max}$ and vice versa, and $Q_{\mathrm{G}}$ remains bounded within $[-Q_{\mathrm{G,\max}},\,Q_{\mathrm{G,\max}}]$. The final term exponentially decays $Q_{\mathrm{G}}(t)$ according to ionic relaxation time constant $\tau_{\mathrm{ion}}$. An approximate analytical solution for \eqref{eq:QG} is presented in the Supplementary Materials under Section~S2.

\subsubsection{Quantum Capacitance}

Accumulation of interfacial charge electrostatically shifts the Fermi level of the graphene channel for an induced carrier density $n=|Q_{\mathrm{G}}(t)|\,\textbf{/}\,(e A_{\mathrm{CH}})$, where $e$ is the elementary charge and $A_{\mathrm{CH}}$ is the channel area. Although the model is formulated using monolayer graphene, this approximation is applied to the trilayer graphene channels investigated in this study. The linear dispersion of monolayer graphene gives a Fermi level $E_F = \hbar v_F\sqrt{\pi n}$, with $\hbar$ the reduced Planck constant and $v_F$ the Fermi velocity. We express this shift as a quantum-capacitance voltage,

\begin{equation}
V_Q(t) = \frac{\hbar v_F}{e}\sqrt{\frac{\pi\,|Q_{\mathrm{G}}(t)|}{e A_{\mathrm{CH}}}}\;\operatorname{sgn}\!\big(Q_{\mathrm{G}}(t)\big),
\label{eq:VQ}
\end{equation}

where the sign factor preserves the polarity of charge accumulation. The effective Fermi-level shift is $E_F(t) = e\,|V_{Q}(t)|$. Consistent with the analysis by Mackin et al. \cite{mackin2014}, the quantum capacitance of the channel is then

\begin{equation}
C_Q(t) = \frac{2\,e^{3}\,A_{\mathrm{CH}}\,\big|V_{Q}(t)\big|}{\pi\,(\hbar v_F)^{2}},
\label{eq:CQ}
\end{equation}
which, upon substitution of Eq.~\eqref{eq:VQ}, reduces to
\begin{equation}
C_Q(t) = \frac{2}{\hbar v_F}\sqrt{\frac{e^3 A_{\mathrm{CH}}\,|Q_{\mathrm{G}}(t)|}{\pi}}.
\label{eq:CQclosed}
\end{equation}

Because $C_Q$ depends on $|V_{Q}(t)|$, it follows graphene's semimetal density of states, increasing in magnitude with the Fermi-level shift for either electron or hole carriers. Eqs.~\eqref{eq:VQ}--\eqref{eq:CQclosed} take the carrier density to be set by the interfacial charge such that $C_Q\to0$ as $Q_{\mathrm{G}}=0$. In measured devices, the channel is strongly p-doped (charge neutrality is discussed in Section~\ref{subsec:experimental_results}), so the total carrier density is given by $n=|n_0 + Q_{\mathrm{G}}/(eA_{\mathrm{CH}})|$ with finite background doping, $n_0$, and $C_Q$ remaining finite at zero gate charge. We do not model $n_0$ explicitly. Rather, the initial charge $Q_{\mathrm{G,init}} = Q_{\mathrm{G,max}}/2$ keeps $C_Q$ finite and effectively captures the background doping along with $I_{\mathrm{intercept}}$.

\subsubsection{Electric Double-Layer Capacitance}

The EDL capacitance increases as ions accumulate at the interface and saturates once the interface is fully populated. It is modeled as

\begin{equation}
C_\mathrm{EDL}(t) = C_\mathrm{EDL,0} + \Delta C_\mathrm{EDL}\,\frac{2\,|Q_\mathrm{G}(t)|}{|Q_\mathrm{G}(t)| + Q_\mathrm{G,max}},
\label{eq:CEDL}
\end{equation}

where $C_{\mathrm{EDL},0}$ is the capacitance at $Q_{\mathrm{G}}(t) = 0$, $C_{\mathrm{EDL},\max}$ is the capacitance reached at $|Q_{\mathrm{G}}| = Q_{G,\max}$, and $\Delta C_{\mathrm{EDL}} = C_{\mathrm{EDL},\max} - C_{\mathrm{EDL},0}$. Because $C_Q$ and $C_{\mathrm{EDL}}$ are connected in series, the equivalent capacitance of the gate branch, $C_{\mathrm{eq}} = C_Q\,C_{\mathrm{EDL}}/(C_Q + C_{\mathrm{EDL}})$, is limited by the smaller of the two.

\subsubsection{Simulation Protocol and Parameter Sweeps}

Simulations were performed using transient analysis in ADS. To mirror the periodic train of 20 negative (potentiating) pulses followed by 20 positive (depressing) pulses applied in experiment, a CSV of experimental device gate current versus time was applied to the simulated device model. Under repeated pulsing, $Q_{\mathrm{G}}$ changes incrementally with each pulse and relaxes between pulses with time constant $\tau_{\mathrm{ion}}$, producing a staircase-like $I_{\mathrm{DS}}(t)$ composed of stable analog conductance states. The initial charge was set to $Q_{G,\mathrm{init}} = Q_{G,\max}/2$, so that the initial quantum capacitance is finite, and $C_{\mathrm{EDL},0}$ was set to $C_{\mathrm{EDL},\max}/2$.

Four parameters were adjusted to examine their effect on the magnitude and linearity of the simulated conductance states: graphene channel area, $A_{\mathrm{CH}}$; interfacial charge saturation, $Q_{G,\max}$; ionic relaxation time, $\tau_{\mathrm{ion}}$; and maximum EDL capacitance, $C_{\mathrm{EDL},\max}$. Each was swept individually while the others were held at their baseline values as shown in Fig.~\ref{fig:ParamSweep}. Because the model is phenomenological, $Q_{G,\max}$, $\tau_{\mathrm{ion}}$, and $C_{\mathrm{EDL},\max}$ are treated as effective fitting parameters rather than independently measured physical quantities.

\section{Results}

\subsection{Measured Thickness-Dependent Conductance Modulation}
\label{subsec:experimental_results}

\begin{figure*}[!t]
    \centering
    \includegraphics[width=\textwidth,height=0.45\textheight,keepaspectratio]{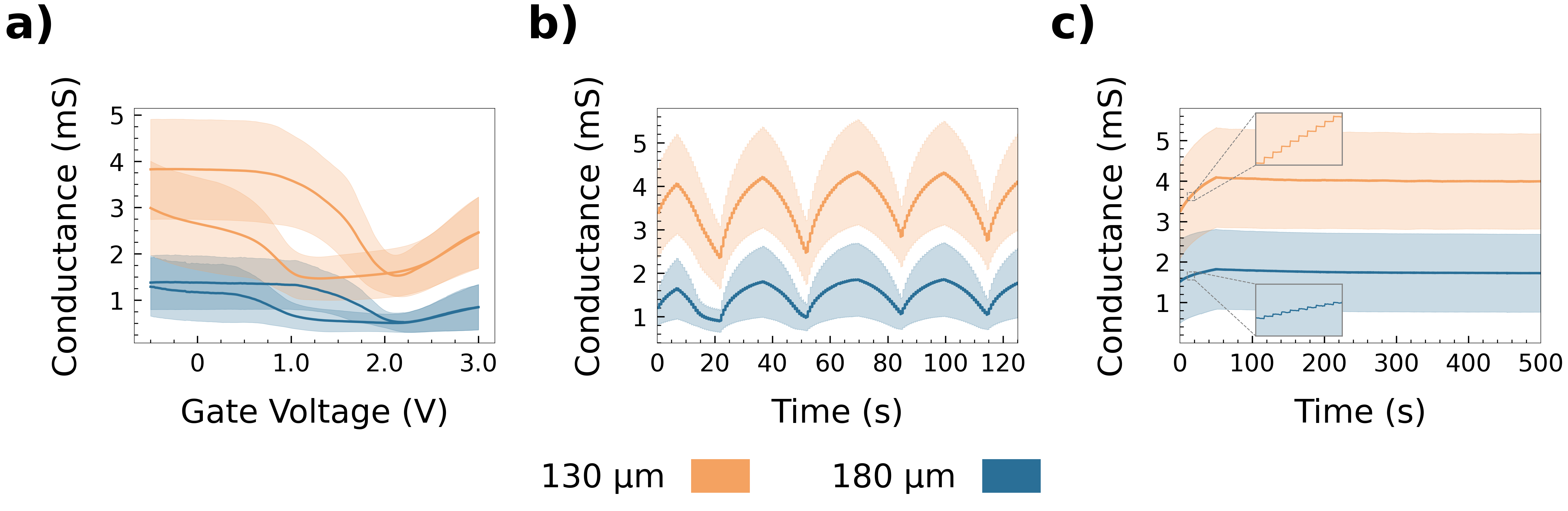}
    \caption{Averaged performance metrics of 130 $\mu$m (orange) and 180 $\mu$m (blue) Nafion macroscale devices. Shaded regions correspond to standard deviation across devices for each Nafion thickness. \textbf{a)} Current-voltage transfer curves where the voltage is swept from -0.5 V to +3.0 V to -0.5 V. \textbf{b)} Ramping-test performance in which 20 consecutive negative write pulses are followed by 20 positive write pulses. \textbf{c)} Synaptic device long-term state retention following 50 negative write pulses starting at 0 s.}
    \label{fig:AvgTests}
\end{figure*}

Electrical characterization was performed on ten graphene--Nafion synaptic transistors with 130~$\mu$m Nafion and five 180~$\mu$m Nafion devices using the current-voltage, ramping, and LTP/STP protocols described in Section~\ref{subsec:characterization}. Fig.~\ref{fig:AvgTests} shows the averaged performance of each thickness, with shaded regions indicating the standard deviation across devices of a given thickness.

Across all three protocols, the 130 $\mu$m Nafion devices consistently exhibited higher baseline channel conductance (averaged across 10 devices) and larger conductance modulation relative to the 180 $\mu$m Nafion devices (averaged across five devices). The current-voltage transfer curves (Fig.~\ref{fig:AvgTests}a) reproduce the characteristic V-shaped response of graphene for both thicknesses. The averaged charge neutrality point occurs at $V_{\mathrm{GS}} =2.169~\pm0.062$~V, indicating that the channel is highly p-doped. This is attributed to the copper etch and tattoo paper transfer process. At $V_{\mathrm{GS}} = -0.5$~V, the 130~$\mu$m devices reach an average conductance of $3.82~\pm1.08$~mS, which is nearly three times the $1.38~\pm0.58$~mS of the 180~$\mu$m devices. Similarly, the conductance minima differ by a similar factor ($1.528~\pm0.447$~mS for 130~$\mu$m devices and $0.521~\pm0.211$~mS for 180~$\mu$m devices). Hysteresis between the forward and reverse sweeps is present for both thicknesses but considerably more pronounced for the 130~$\mu$m devices. The standard deviation bands on the order of 1 mS reflects substantial device-to-device variability.

In the ramping test (Fig.~\ref{fig:AvgTests}b), the 130 $\mu$m devices similarly cycle through a larger conductance range under potentiation and depression pulse trains. 130~$\mu$m devices attain average conductance ranges of $1.99~\pm1.41$~mS and average per-pulse conductance changes of $|\Delta G_{\mathrm{pulse}}| = 0.082~\pm0.026$~mS/pulse whereas the 180~$\mu$m devices achieve $0.970~\pm0.887$~mS and average per-pulse conductance changes of $|\Delta G_{\mathrm{pulse}}| = 0.040~\pm0.017$~mS/pulse. The levels test (Fig.~S1 in the Supplementary Materials) displays a similar trend. The long-term retention test (Fig.~\ref{fig:AvgTests}c) shows the 130~$\mu$m devices plateauing at larger conductance values ($4.09~\pm1.27$~mS) compared to 180~$\mu$m devices ($1.82~\pm1.02$~mS) following repeated potentiation pulsing, and a least-squares fit yields state retention time constants of $\tau = 107.21~\pm0.36$~s (with root mean square error, $\mathrm{RMSE} = 0.00449$) and $\tau = 124.71~\pm0.13$~s ($\mathrm{RMSE} = 0.00132$), respectively.

Thinner-membrane 130 $\mu$m devices demonstrate larger per-pulse conductance modulation and conductance ranges, indicating systematic differences in conductance modulation between Nafion thicknesses despite substantial device-to-device variability. These thickness-dependent trends provide an experimental basis for evaluating the compact model's ability to capture device behavior and identify opportunities for optimizing synaptic performance.

\subsection{Parametric Analysis of the Graphene--Ionic Circuit Model Parameters}

\begin{figure*}[!t]
    \centering
    \includegraphics[width=\textwidth,height=0.4\textheight,keepaspectratio]{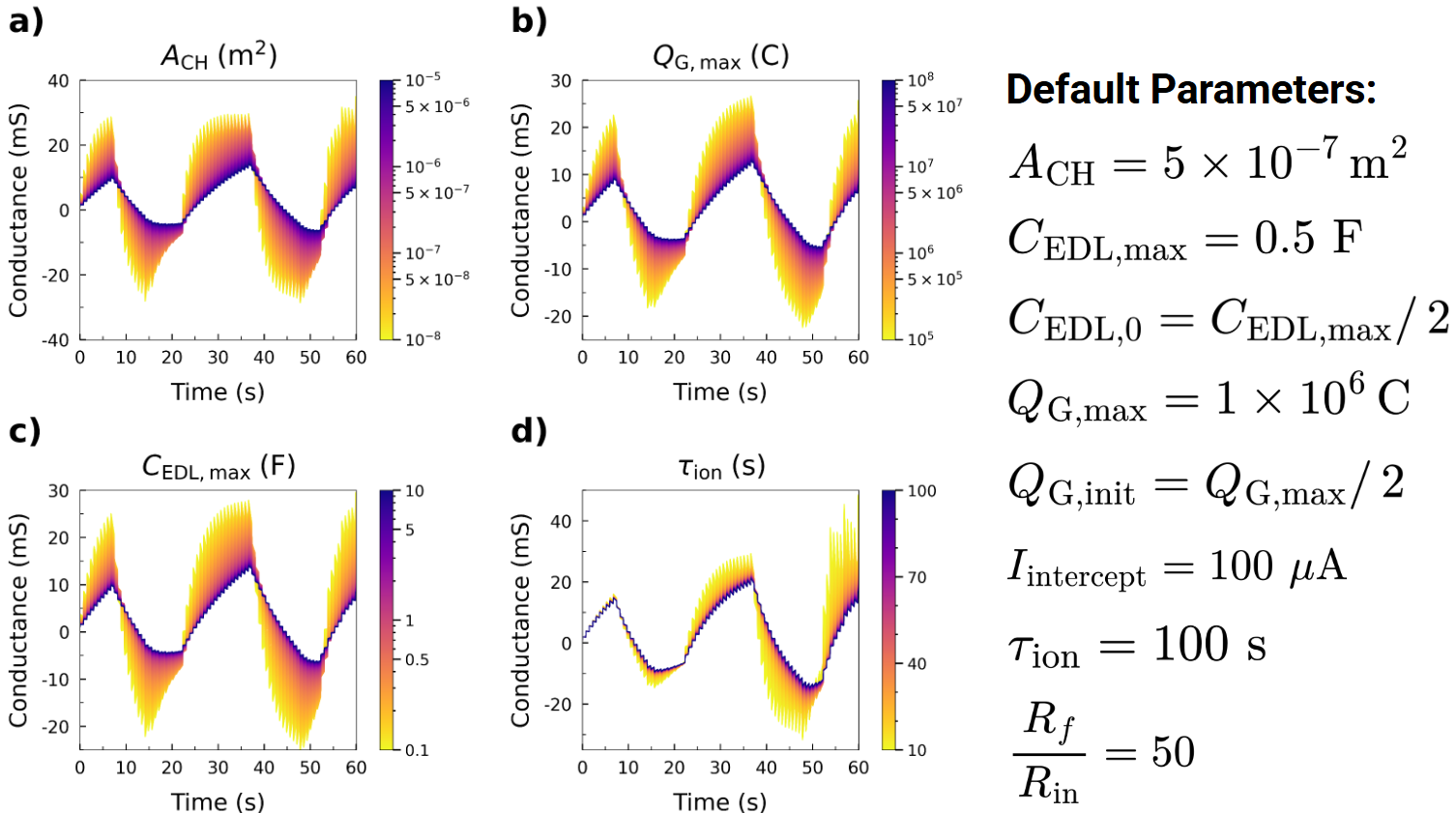}
    \caption{Simulated ramping-test performance of graphene--ionic equivalent circuit model with varied parameters: graphene channel area ($A_{\mathrm{CH}}$), interfacial charge saturation ($Q_{G,\max}$), maximum EDL capacitance ($C_{\mathrm{EDL},\max}$), and ionic relaxation time constant ($\tau_{\mathrm{ion}}$). Each parameter was individually swept. The default values held constant for each unswept parameter are indicated on the right.}
    \label{fig:ParamSweep}
\end{figure*}

We examined how compact circuit model parameters shape the simulated ramping-test response. Fig.~\ref{fig:ParamSweep} shows the simulated response as $A_{\mathrm{CH}}$ (Fig.~\ref{fig:ParamSweep}a), $Q_{G,\max}$ (Fig.~\ref{fig:ParamSweep}b), $C_{\mathrm{EDL},\max}$ (Fig.~\ref{fig:ParamSweep}c), and $\tau_{\mathrm{ion}}$ (Fig.~\ref{fig:ParamSweep}d) are individually swept with the remaining parameters held at the default values listed in the figure. These sweeps focus on how each parameter sets the size of the per-pulse change, the total conductance modulation range, and the linearity by which changes in conductance follow the pulse train. The parameter ranges were selected to illustrate how variations in each parameter can produce both linear and nonlinear conductance modulation. Because fitted parameters reach unphysical magnitudes, they are interpreted as effective quantities that capture model trends rather than predict absolute device behavior.

Increasing $A_{\mathrm{CH}}$ from $10^{-8}$ to $10^{-5}$~m$^2$ compresses the conductance range from 63.64~mS to 20.40~mS while improving the linearity of modulation (Fig.~\ref{fig:ParamSweep}a). Because the induced carrier density scales as $|Q_{\mathrm{G}}|/(eA_{\mathrm{CH}})$, a larger channel dilutes the same injected charge, which reduces the Fermi-level shift and the resulting change in conductance per pulse. Experimentally, $A_{\mathrm{CH}}$ corresponds to the geometry of the tattoo paper-defined channel, so smaller channels are expected to show larger and coarser conductance steps per unit interfacial charge at the expense of analog resolution.

Increasing $Q_{G,\max}$ from $10^{5}$ to $10^{8}$~C reduces the peak-to-peak conductance from 49.10~mS to 18.21~mS, and the potentiation and depression ramps become progressively more uniform (Fig.~\ref{fig:ParamSweep}b). The reduction in amplitude arises because the initial charge is set to $Q_{G,\mathrm{init}}=Q_{G,\max}/2$. A larger $Q_{G,\max}$ places the device at a larger initial charge and hence a larger quantum capacitance, $C_Q\propto\sqrt{|Q_{\mathrm{G}}|}$. A given pulse charge then produces a smaller capacitor-voltage change, $\Delta Q = C_{\mathrm{eq}}\Delta V$, and thus a smaller conductance change. A larger $Q_{G,\max}$ also makes the ramps more uniform. The saturation factor in Eq.~\eqref{eq:QG} depends on $Q_{\mathrm{G}}/Q_{G,\max}$, so each charge pulse shifts it by only $\Delta Q/Q_{G,\max}$. For large $Q_{G,\max}$ the factor therefore changes little over the pulse train, and the step size remains approximately constant. For small $Q_{G,\max}$, each pulse shifts the factor substantially, so $Q_{\mathrm{G}}$ approaches $\pm Q_{G,\max}$ within a few pulses. The steps are large at first and flatten as the state saturates. Physically, $Q_{G,\max}$ represents the mobile-ion population that can couple to the graphene surface and is therefore expected to depend on membrane thickness and ion species availability.

Increasing $C_{\mathrm{EDL},\max}$ from 0.1 to 10~F lowers the modulation from 54.76~mS to 20.32~mS (Fig.~\ref{fig:ParamSweep}c). Since $C_{\mathrm{EDL}}$ is in series with $C_Q$, the gate branch is limited by the smaller capacitance. A small $C_{\mathrm{EDL},\max}$ therefore produces a large potential change per unit charge and coarse, large steps. As $C_{\mathrm{EDL},\max}$ grows, the branch is expected to approach the regime where the quantum capacitance dominates, analogous to the $C_{ox}\gg C_q$ limit of the quantum capacitance-limited graphene transistor \cite{parrish2012}. Physically, a larger $C_{\mathrm{EDL},\max}$ describes a more effective screening interface, in which the same programming charge produces a smaller shift in channel potential and hence finer conductance resolution.

Finally, $\tau_{\mathrm{ion}}$ controls retention rather than amplitude alone (Fig.~\ref{fig:ParamSweep}d). At $\tau_{\mathrm{ion}} = 10$~s, ions relax substantially between pulses. Large amplitude variations between 20-pulse potentiation and depression chains represent volatile short-term plasticity. The largest attained conductance maximum at this condition is 48.46~mS. At $\tau_{\mathrm{ion}} = 100$~s, which is longer than the 60~s time interval of the test, the charge accumulated during each pulse is retained, resulting in a linear and lower magnitude conductance switching regime. The largest conductance maximum attained is 21.05~mS, which is 56.6\% smaller than that for $\tau_{\mathrm{ion}} = 10$~s.

Together, $A_{\mathrm{CH}}$, $Q_{G,\max}$, and $C_{\mathrm{EDL},\max}$ set the conductance change per pulse. Increasing any one of them increases the equivalent gate capacitance, $C_{eq}$, reducing the capacitor-voltage change for a given pulse, and consequently, the conductance step size and total modulation range. In contrast, $\tau_{\mathrm{ion}}$ governs the relaxation of interfacial charge between pulses and thus the persistence of programmed conductance changes. As a result, the same experimental modulation can therefore be reproduced by more than one combination of these parameters.

\subsection{Fitting Circuit Model Parameters to Experimental Devices}

\begin{figure*}[!t]
    \centering
    \includegraphics[width=\textwidth,height=0.45\textheight,keepaspectratio]{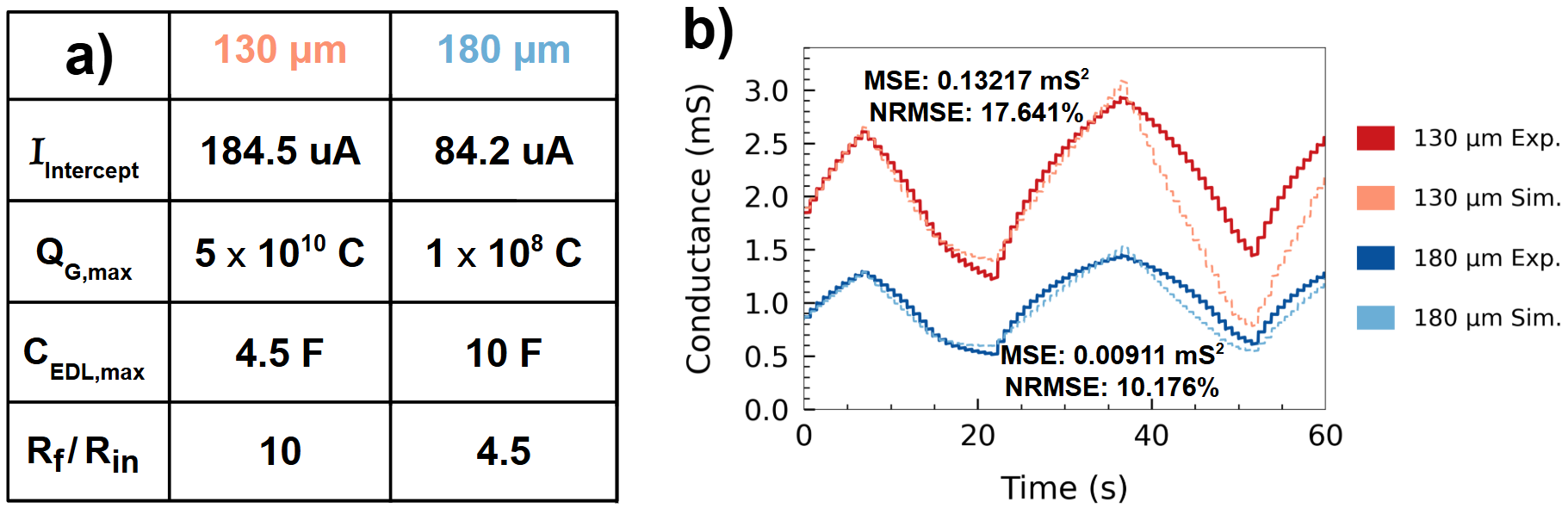}
    \caption{Simulated (solid) and experimental (dotted) ramp-testing performance of macroscale devices fabricated with 130 $\mu$m (blue) and 180 $\mu$m (red) Nafion membranes. Identical pulsing schemes are applied to experimental and simulated graphene-Nafion devices. \textbf{a)} The fitted values of $I_{\mathrm{intercept}}$, $Q_{\mathrm{G,max}}$, $C_{\mathrm{EDL},\max}$, and $R_f/R_{\mathrm{in}}$. All other parameters are held constant with $\tau_{\mathrm{ion}}=100$~s, $Q_{\mathrm{G,init}} = Q_{G,\max}/\,2$, $C_{\mathrm{EDL,0}} = C_{\mathrm{EDL,max}}/\,2$, and $A_{\mathrm{CH}} = 1.7~\times10^{-5} ~\mathrm{m^2}$. \textbf{b)} Simulated and experimental conductance traces, with the mean squared error (MSE) and normalized-range root-mean-squared error (NRMSE) displayed for each fit.}
    \label{fig:Comparison}
\end{figure*}

To test whether the model can quantitatively reproduce measured behavior, we fit simulated transient responses to two representative devices, one fabricated with 130~$\mu$m Nafion and one with 180~$\mu$m Nafion. For each device, $I_{\mathrm{intercept}}$, $Q_{G,\max}$, $C_{\mathrm{EDL},\max}$, and $R_f/R_{\mathrm{in}}$ were adjusted, while $\tau_{\mathrm{ion}}=100$~s (same order as the retention time constants extracted from the measured decay in Fig.~\ref{fig:AvgTests}c), and $A_{\mathrm{CH}}=1.7\times10^{-5}~\mathrm{m^2}$ (measured channel area that is similar across both devices) were held at default values. The fitted parameters are listed in Fig.~\ref{fig:Comparison}a, and the resulting simulated and experimental traces are compared in Fig.~\ref{fig:Comparison}b.

The model reproduces the overall conductance range and asymmetry between the rising and falling segments for both devices (Fig.~\ref{fig:Comparison}b). The 180~$\mu$m fit is the closer of the two, with $\mathrm{MSE}= 0.00911~\mathrm{mS^2}$ and $\mathrm{NRMSE}=10.18\%$. The 130~$\mu$m fit has $\mathrm{MSE}= 0.13217~\mathrm{mS^2}$ and $\mathrm{NRMSE}=17.64\%$. Since MSE scales with the square of the signal amplitude, the 2.2 times larger conductance range of the experimental 130~$\mu$m device accounts for a large part of that difference. The NRMSE, which normalizes the RMSE by the experimental conductance range, is a more appropriate comparison and shows a 1.7 times larger relative error for the 130 $\mu$m device. The largest deviations in the 130~$\mu$m fit occur between the second potentiation peak and the following depression trough (from 36~s to 51~s), where the simulated response overshoots the measured turning points, while the 180~$\mu$m trace is tracked closely by simulation throughout the pulsing sequence.

When comparing two devices, the fitted parameters scale consistently with Nafion thickness (Fig.~\ref{fig:Comparison}a). Increasing thickness by 38.5\% by moving from 130~$\mu$m to 180~$\mu$m devices, $I_{\mathrm{intercept}}$ decreases by 54.4\% from 184.5 to 84.2~$\mu$A (1.845~mS and 0.842~mS respectively), $C_{\mathrm{EDL},\max}$ increases by 122\% from 4.5 to 10~F, and $R_f/R_{\mathrm{in}}$ decreases by 55\% from 10 to 4.5. The fitted $Q_{G,\max}$ decreases with thickness from $5\times10^{10}$~C to $1\times10^{8}$~C, which by itself increases modulation (Fig.~\ref{fig:ParamSweep}b) and partially compensates the other changes. Because $Q_{G,\max}$ and $C_{\mathrm{EDL},\max}$ both scale the capacitive conductance modulation amplitude and device nonlinearity, the fit is partially degenerate. The $R_f/R_{\mathrm{in}}$ factor amplifies the channel conductance magnitude once the desired nonlinearity is reached. Hence, trends in $Q_{G,\max}$, $C_{\mathrm{EDL},\max}$, and gain must be examined in tandem while the baseline current is individually a reliable thickness indicator.

\subsection{Implications for Synaptic Device Optimization}
\color{black}
Beyond reproducing the measured device response, the compact model provides a framework for predicting how geometric and interfacial modifications could tailor synaptic behavior. For example, reducing the graphene channel area is predicted to increase the induced carrier density for a given interfacial charge and produce larger conductance changes per programming pulse (Fig.~\ref{fig:ParamSweep}a). This could improve the magnitude of synaptic weight updates, though at the expense of analog resolution, making channel dimensions an important design parameter for balancing modulation range and the number of accessible conductance states. The relative magnitudes of the graphene quantum capacitance and EDL capacitance also provide a route for engineering the device response.

Ionic membrane thickness and interfacial capacitance provide complementary design parameters for tailoring the balance between programming response, retention, and analog conductance resolution. Increasing $C_{\mathrm{EDL},\max}$ through modifications to the electrolyte composition or membrane thickness, for example, moves the series gate capacitance toward the quantum-capacitance-limited regime ($C_{\mathrm{EDL}} \gg C_Q$ and $C_{\mathrm{eq}} \approx C_Q$). Here, the finite density of states of graphene becomes the dominant contribution to the gate capacitance, making the channel response increasingly sensitive to its carrier density. Conversely, reducing the EDL capacitance shifts the device towards an EDL-limited regime, in which ionic interfacial properties dominate the capacitive response. These distinct regimes offer a means to tune the sensitivity and resolution of synaptic weight updates. Decreasing membrane thickness and therefore ionic transport distance between the gate and graphene channel also enables faster ionic redistribution (lower $\tau_{\mathrm{ion}}$), increasing the magnitude of weight updates.

\section{Conclusion}

In this work, graphene--Nafion ECRAM devices with $130~\mu$m and $180~\mu$m dry membrane thicknesses were fabricated and electrically characterized  using current-voltage, ramping, levels, and LTP/STP protocols. The thinner $130~\mu$m devices consistently exhibited larger baseline conductance and conductance modulation that was more than proportional to changes in membrane thickness. To capture this synaptic behavior in a form suitable for circuit-level simulation, we developed a physics-based compact model that enables transient simulations of pulse-driven potentiation, depression, and retention. Our model governs the in-series graphene quantum capacitance and EDL capacitance combination by driving, saturating, and relaxing $Q_{\mathrm{G}}(t)$. Parameter sweeps showed that an increase in the channel area, saturation charge, or double-layer capacitance reduce the total and per-pulse conductance modulation range, whereas the relaxation time determines how much each conductance change persists.

Fitting measured devices with these parameters suggests that membrane thickness affects more than a single geometric factor, with candidate contributions including the mobile-ion population available at the interface, the ionic series resistance between the gate and channel, and the hydration state of the membrane. Because the saturation charge, channel area, and EDL capacitance all scale conductance modulation amplitude and device nonlinearity, fitted values are degenerate to each other and should be treated as effective parameters as opposed to being absolutely physical.

This combined experimental and modeling approach provides a computationally efficient, circuit-simulator-compatible framework for linking graphene--ionic interfacial dynamics to device-level synaptic response. It addresses the broader need for accessible predictive models that connect ionic device physics to circuit-level design. Combined with the dendritic and metaplastic functionalities previously demonstrated in graphene--Nafion devices and their use in in-sensor computing, the modeling of synaptic plasticity established here positions the biocompatible, mechanically flexible graphene--ionic device platform as a promising building block that can be readily integrated into more complex bio-interfaced neuromorphic hardware.

\section*{Acknowledgment}

The authors thank the Texas Materials Institute (TMI) and the Microelectronics Research Center (MRC) at The University of Texas at Austin for providing access to their facilities and for technical support. The authors acknowledge Keysight Technologies for providing the PathWave Advanced Design System (ADS) software licenses used in this work. All circuit simulations were performed using Keysight PathWave ADS 2026 (Keysight Technologies, Santa Rosa, CA, USA).

\end{document}


\maketitle
\begin{center}\small
\textsuperscript{1}Department of Physics, The University of Texas at Austin, Austin, TX 78712 USA (former affiliation)\\
\textsuperscript{2}Department of Materials Science and Engineering, Cornell University, Ithaca, NY 14853 USA (current affiliation)\\
\textsuperscript{3}Chandra Family Department of Electrical and Computer Engineering, The University of Texas at Austin, Austin, TX 78712 USA\\
\textsuperscript{4}Microelectronics Research Center, The University of Texas at Austin, Austin, TX 78712 USA\\[3pt]
\textsuperscript{*}Shaan Sidhwani and Utkarsh Misra contributed equally to this work.\\
Corresponding author: Jean Anne C. Incorvia (\texttt{incorvia@austin.utexas.edu})
\end{center}
\renewcommand{\thesection}{S\arabic{section}}

\setcounter{figure}{0}
\renewcommand{\thefigure}{S\arabic{figure}}
\setcounter{equation}{0}
\renewcommand{\theequation}{S\arabic{equation}}

\section{Electrical Characterization with the Levels Test Protocol}
\label{subsec:levels_characterization}

\begin{figure}[htbp]
    \centering
    \includegraphics[width=\linewidth,height=0.38\textheight,keepaspectratio]{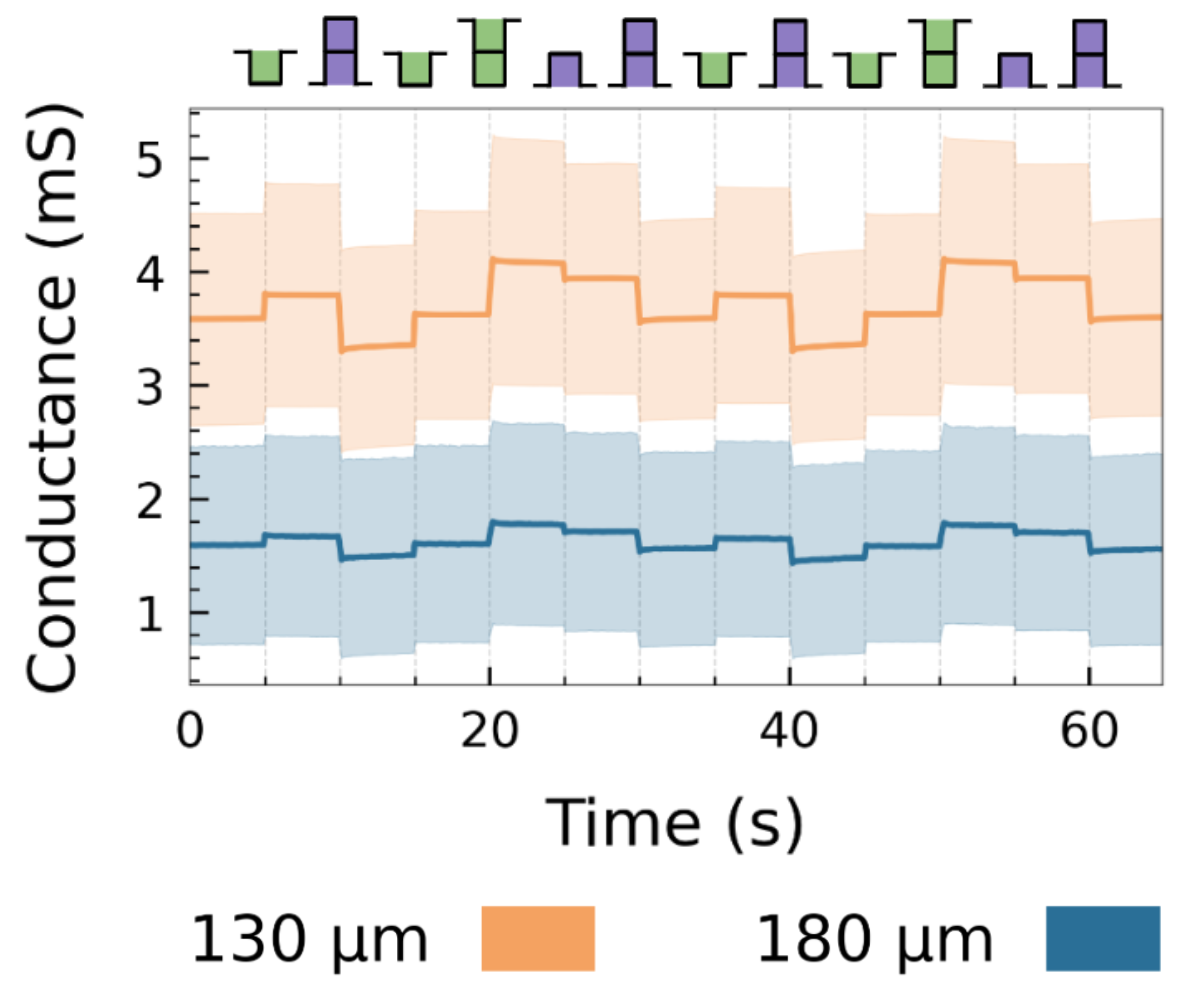}
    \caption{Averaged modulated channel conductance of 130 $\mu$m (orange) and 180 $\mu$m (blue) Nafion macroscale devices in levels test in response to positive (purple) and negative (green) write current pulses. Shaded regions correspond to standard deviations in conductance across both Nafion thicknesses.}
    \label{fig:LevelsTest}
\end{figure}

In addition to the ramping test, the levels test further evaluates the stability of discrete, analog conductance states under alternating potentiation and depression pulses of two different magnitudes. As shown in Fig.~\ref{fig:LevelsTest}, 130~$\mu$m devices exhibit significantly larger swings between programmed conductance states than 180~$\mu$m devices under identical $I_{\mathrm{G}}$ pulsing, consistent with the enhanced modulation observed in the ramping test. Both device groups demonstrate distinguishable conductance levels with nonvolatile relaxation during the 5-second intervals between pulses. The magnitude-dependent response highlights the ability of the graphene--Nafion interface to support multiple programmable conductance states.

\section{Analytical Solution for the Interfacial Charge}
\label{subsec:analytical_soln}

For the programming $I_{\mathrm{G}}$ input waveforms used in the ramping and LTP/STP (main-text Fig.~3) and levels (Fig. \ref{fig:LevelsTest}) tests, $I_{\mathrm{pulse}}(t)$ is approximated as a sequence of rectangular current pulses separated by zero-current intervals. Specifically, during each pulse segment, $m$, defined over interval $t_m \leq t < t_{m+1}$, the programming current is $I_{\mathrm{pulse}}(t) \approx I_{\mathrm{m}}$, whereas $I_{\mathrm{pulse}}(t)=0$ between successive pulses. Using $\operatorname{sgn}(I_{\mathrm{m}})\cdot I_{\mathrm{m}} = |I_{\mathrm{m}}|$, main-text Eq.~(1) therefore reduces to a linear differential equation in $Q_{\mathrm{G}}$:

\begin{equation}
\frac{dQ_{\mathrm{G}}}{dt} = I_{\mathrm{m}}-\,Q_{\mathrm{G}}\left(\frac{1}{\tau_{\mathrm{ion}}}
+
\frac{|I_{\mathrm{m}}|}{Q_{G,\max}}
\right)
=
I_{\mathrm{m}}-\frac{Q_{\mathrm{G}}}{\tau_m},
\qquad
\frac{1}{\tau_m}
=
\frac{1}{\tau_{\mathrm{ion}}}
+
\frac{|I_{\mathrm{m}}|}{Q_{G,\max}}.
\label{eq:SI_taum}
\end{equation}

For a fixed nonzero pulse current, increasing $Q_{G,\max}$ increases $\tau_m$ toward $\tau_{\mathrm{ion}}$ from below. The corresponding steady-state charge for segment $m$ is obtained by setting $dQ_{\mathrm{G}}/dt=0$, giving:
\begin{equation}
Q_{0,m}
=
I_{\mathrm{m}}\tau_m
=
\frac{I_{\mathrm{m}}}
{1/\tau_{\mathrm{ion}}+|I_{\mathrm{m}}|/Q_{G,\max}}.
\label{eq:SI_Qss}
\end{equation}
The governing equation therefore becomes
$dQ_{\mathrm{G}}/dt=-(Q_{\mathrm{G}}-Q_{0,m})/\tau_m$, whose solution is
\begin{equation}
Q_{\mathrm{G}}(t)
=
Q_{0,m}
+
\left[Q_{\mathrm{G}}(t_m)-Q_{0,m}\right]
\exp\!\left(-\frac{t-t_m}{\tau_m}\right).
\label{eq:SI_QGsol}
\end{equation}

The initial condition for each transient simulation is defined as $Q_{\mathrm{G}}(t_0)=Q_{G,\mathrm{init}}$. Subsequent segments inherit the charge at the preceding segment's endpoint, ensuring continuity across pulse edges. During a nonzero pulse, $\tau_m<\tau_{\mathrm{ion}}$, 
and the charge approaches $Q_{0,m}$, whose magnitude is 
bounded by $Q_{G,\max}$. Between pulses ($I_{\mathrm{m}}=0$), $\tau_m=\tau_{\mathrm{ion}}$ 
and $Q_{0,m}=0$, yielding exponential relaxation:
\begin{equation}
Q_{\mathrm{G}}(t)=Q_{\mathrm{G}}(t_m)
\exp\!\left(-\frac{t-t_m}{\tau_{\mathrm{ion}}}\right).
\end{equation}

\section{Verilog-A Listings for Quantum Capacitance and EDL Capacitance}
\label{subsec:veriloga_listings}

In the Verilog-A listings below, $I_{\mathrm{pulse}}(t)$ is evaluated as the capacitor current $C \cdot dV/dt$ using the capacitance from the previous solver step, and main-text Eq.~(1) is integrated numerically with the simulator's adaptive time step. Eqs.~\eqref{eq:SI_QGsol} and \eqref{eq:SI_Qss} therefore provide an independent check on the simulated $Q_{\mathrm{G}}(t)$.

\begin{valisting}{Listing S1: Verilog-A Model of the Graphene Quantum Capacitance $C_Q(Q_{\mathrm{G}})$}
`include "constants.vams"
`include "disciplines.vams"

module C_Q (p, n);
  inout p, n;
  electrical p, n;

  // Physical Constants
  parameter real PI       = 3.14159265358979323846;
  parameter real hbar     = 1.054571817e-34 from (0:inf);
  parameter real q_e      = 1.602176634e-19 from (0:inf);
  parameter real v_F      = 1e6 from (0:inf);

  // C_Q and QG Parameters
  parameter real QGmax;             // saturation interfacial charge [C]
  parameter real tau_ion;            // ionic relaxation time constant [s]
  parameter real QG_init;           // initial interfacial charge [C]
  parameter real A_ch;               // graphene channel area [m^2]
  parameter real Q_eps;              // included to avoid sqrt(0) denominator singularity [C]

  integer has_fired;
  real dVdt;
  real QG;
  real dQGdt;
  real sign_QG;
  real sign_Ipulse;
  real V_Q;
  real Cdyn;
  real Cdyn_prev;
  real Ipulse;

  analog begin
    dVdt = ddt(V(p,n));
    if (has_fired == 0) begin
      has_fired = 1;
      dVdt = 0.0;
      if (QG_init > 0.0) sign_QG = 1.0;
      else if (QG_init < 0.0) sign_QG = -1.0;
      else sign_QG = 0.0;
      V_Q = (hbar*v_F/q_e) * sqrt(PI*(abs(QG_init)+Q_eps)/(q_e*A_ch)) * sign_QG;
      Cdyn_prev = (A_ch*2.0*pow(q_e,3)*abs(V_Q)) / (PI*pow(hbar*v_F,2));
    end

    Ipulse = Cdyn_prev * dVdt;
    if (Ipulse > 0.0) sign_Ipulse = 1.0;
    else if (Ipulse < 0.0) sign_Ipulse = -1.0;
    else sign_Ipulse = 0.0;
    dQGdt = Ipulse*(1.0 - sign_Ipulse*(QG/QGmax)) - QG/tau_ion;
    QG = idt(dQGdt, QG_init);
    if (QG > 0.0) sign_QG = 1.0;
    else if (QG < 0.0) sign_QG = -1.0;
    else sign_QG = 0.0;
    V_Q = (hbar*v_F/q_e) * sqrt(PI*(abs(QG)+Q_eps)/(q_e*A_ch)) * sign_QG;
    Cdyn = (A_ch*2.0*pow(q_e,3)*abs(V_Q)) / (PI*pow(hbar*v_F,2));
    I(p,n) <+ Cdyn_prev*dVdt;
    Cdyn_prev = Cdyn;
  end
endmodule
\end{valisting}

\begin{valisting}{Listing S2: Verilog-A Model of the Electric Double-Layer Capacitance $C_{\mathrm{EDL}}(Q_{\mathrm{G}})$}
`include "constants.vams"
`include "disciplines.vams"

module C_EDL (p, n);
  inout p, n;
  electrical p, n;

  // Interfacial charge (QG) and EDL parameters
  parameter real QGmax;
  parameter real tau_ion;
  parameter real QG_init;
  parameter real A_ch;
  parameter real C_EDL0;
  parameter real C_EDLmax;

  integer has_fired;
  real dVdt;
  real QG;
  real dQGdt;
  real sign_Ipulse;
  real denom;
  real Cdyn;
  real Cdyn_prev;
  real Ipulse;

  analog begin
    dVdt = ddt(V(p,n));
    if (has_fired == 0) begin
      has_fired = 1;
      dVdt = 0.0;
      denom = abs(QG_init) + QGmax;
      Cdyn_prev = A_ch*(C_EDL0 + (C_EDLmax - C_EDL0)*(2.0*abs(QG_init)/denom));
    end

    Ipulse = Cdyn_prev * dVdt;
    if (Ipulse > 0.0) sign_Ipulse = 1.0;
    else if (Ipulse < 0.0) sign_Ipulse = -1.0;
    else sign_Ipulse = 0.0;
    dQGdt = Ipulse*(1.0 - sign_Ipulse*(QG/QGmax)) - QG/tau_ion;
    QG = idt(dQGdt, QG_init);
    denom = abs(QG) + QGmax;
    Cdyn = C_EDL0 + (C_EDLmax - C_EDL0)*(2.0*abs(QG)/denom);
    I(p,n) <+ Cdyn_prev*dVdt;
    Cdyn_prev = Cdyn;
  end
endmodule
\end{valisting}